\documentclass[graybox, envcountchap]{svmult}

\usepackage{makeidx}         
\usepackage{graphicx}        
\usepackage{multicol}        
\usepackage[bottom]{footmisc}

\usepackage{newtxtext}       %
\usepackage[varvw]{newtxmath}       

\makeindex             

\begin{document}

\title*{Measuring and modelling the production and propagation of information in the public information environment}
\titlerunning{Measuring and modelling information production and propagation}

\author{Lewis Mitchell\orcidID{0000-0001-8191-1997}}
\institute{Lewis Mitchell \at Adelaide Data Science Centre, \\School Mathematical Sciences, \\Adelaide University, SA 5005\\\email{lewis.mitchell@adelaide.edu.au}
}
%
%
\maketitle

\abstract*{The dissemination of information on online social media platforms has become a critical aspect of modern communication. However, `information’ is a loaded term, having different meanings for different audiences. While the general public and policy-makers might reasonably conceptualise information as the opposite of mis/disinformation, the term holds a much more precise meaning for computer scientists and mathematicians, in terms of the scientific field of information theory. Here we propose different `scales’ for information, from the human-scale `macro-information’ of mis/disinformation and its opposite, to the smaller-scale `micro-information’ of the bits and bytes of information theory. We argue for the study of an intermediate `meso-information’, which exists at the level of words and phrases, and which allows for the deployment of quantitative tools for micro-information, while preserving some of the explainability and interpretability of macro-information. Moreover, we show how the propagation and production of meso-information can be modelled using an explainable mathematical modelling framework called the `quoter model’, and discuss some of its implications.}

\abstract{The dissemination of information on online social media platforms has become a critical aspect of modern communication. However, `information’ is a loaded term, having different meanings for different audiences. While the general public and policy-makers might reasonably conceptualise information as the opposite of mis/disinformation, the term holds a much more precise meaning for computer scientists and mathematicians, in terms of the scientific field of information theory. Here we propose different `scales’ for information, from the human-scale `macro-information’ of mis/disinformation and its opposite, to the smaller-scale `micro-information’ of the bits and bytes of information theory. We argue for the study of an intermediate `meso-information’, which exists at the level of words and phrases, and which allows for the deployment of quantitative tools for micro-information, while preserving some of the explainability and interpretability of macro-information. Moreover, we show how the propagation and production of meso-information can be modelled using an explainable mathematical modelling framework called the `quoter model’, and discuss some of its implications.}

\section{Introduction}
\label{sec:1}
This chapter concerns the generation of information in the public information environment, and the spread of that information throughout social networks. With the number and scale of societal threats such as mis/disinformation operations expanding, including in the Indo-Pacific region \cite{strategicupdate2020}, there is a pressing need to understand the mechanisms of information production as well as to map online information and influence pathways. In order to respond effectively to grey-zone threats, as well as to counter the erosion of public trust in traditional sources facilitated by social media \cite{boey2014dsto}, a quantitative understanding of the process of collective information processing is fundamental. However, this is a somewhat challenging topic, even to define. Firstly, how do we define `information’ for this purpose? There are a number of different definitions that we might make, and appropriate approaches for measurement and modelling necessarily follow from these. We therefore start with a discussion of the question of what we mean by information, and situate the approaches described in this chapter within a framework for thinking about information at different levels. We then describe a variety of methods for measuring information flow over social networks (particularly online social networks), as well as some modelling approaches motivated by these measurement techniques. These approaches include mathematical methods for describing the transmission of information, as well as a new approach for simulating the combined production and propagation of information in social networks. We conclude with a discussion of some suggestions for future research directions in this area.

\section{What do we mean by information?}
\label{sec:2}
Here, \emph{information} is a loaded term, encompassing many different meanings for different readership groups depending on their technical background. For the general reader, information has a much broader (and more loosely-defined) meaning than it does for a mathematician or scientist, for whom precise (and therefore more limiting) definitions are essential. It is helpful therefore in this chapter to propose a framework to think about different `levels’ of information. Such a framework naturally aligns with the with the macro-, meso-, and micro-levels of behavioural dynamics discussed in other Chapters. In the following, we first introduce the two ends of the spectrum, macro- and micro-information, and highlight their strengths and shortcomings. We then introduce the meso-level idea of information that attempts to unite the strengths and minimise the weaknesses of the macro and micro concepts.

\subsection{Macro-information}
\label{subsec:2}
For the general public, information can mean facts and figures, news, stories, or ‘things that are true’ -- in contrast to mis/disinformation. We define a `macro' scale for information as being information that is publically available, in human-understandable terms: the daily news, societal values, etc. We think of information as content that provides us with knowledge to improve, learn, or update our understanding/orientation towards a particular topic or object. At this macro-scale, information is meaning, and information informs. We might think of a news broadcast as being ‘information-rich’, and entertainment programs as being ‘information-poor’. This rich-poor concept has been applied in a variety of contexts, including health \cite{rector2001information}, agriculture \cite{lawrence1994information}, economics \cite{falkinger2008limited}, even librarianship \cite{kagan2000growing} and hiring practices \cite{liu2006new}. Macro-information is undoubtedly important for policy-makers, as it allows informed decisions to be made. However, this is predicated on an expansive human effort of information generation and validation, and dealing with uncertainty, which we will contrast with the micro-scale below. 

With regards to online social networks and the public information environment, we typically think about information as something that is \emph{valuable}, and can contrast it with mis/disinformation. This is itself problematic, because it suggests a notion of ‘absolute truth’ in information, whereas misleading content can be formed by an inappropriate interpretation of facts – so-called ‘alternative facts’ \cite{himma2017alternative}. Restricting ourselves to a narrower notion of mis/disinformation as ‘claims that have been verified to be demonstrably false’, and (macro-)information as the opposite of this, there still exist substantial challenges for researchers. To verify claims as being true or false requires a significant amount of human effort and judgement. Databases stored in websites like \texttt{snopes.com} or \texttt{politifact} utilise the efforts of large teams of fact-checkers as well as volunteers to verify and refute claims made online, that is, to establish how \emph{informative} a particular piece of content is. From these databases, it is possible to perform quantitative information research. For example, verified false news has been found to spread ``further, faster, deeper, and more broadly" than true news on Twitter \cite{vosoughi2018spread}, using data from 6 different fact-checking websites combined with machine learning algorithms. Looking at more traditional news media, an analysis of a panel of 100,000 Nielsen viewers found that false news accounted for only 0.15\% of Americans’ overall news diet \cite{allen2020evaluating}. In both cases, and in similar studies of true and false news, a common feature is that the verification of what is true and false requires substantial effort, either through fact-checking or forming and analysing large survey panels. Adding to this the need to make precise definitions of what constitutes useful, meaningful information, it is clear that the quantitative study of macro-information, while undeniably important, is demanding and not highly scalable.

\subsection{Micro-information}
At the other end of the spectrum to macro-information, where the notion of meaningful information is ill-defined and difficult to quantify, is what we will term \emph{micro-information}. This form of information is fundamentally a sequence of symbols -- 1’s and 0’s that encode some message -- and is the form of data familiar to computer scientists and information theoreticians. At this micro-scale, information is abundant, and easy to collect through passive sensors -- counting the number of packets passing through some portion of a computer network, for example. Furthermore, the meaning of symbols is not the important question; information theoreticians are concerned instead with questions like the capacity of some channel to transmit these symbols. These are the sorts of questions that are the domain of traditional information theory, invented by Claude Shannon in 1948 \cite{shannon1948mathematical}. In fact, the difference between \emph{meaningful} macro-information and the underlying symbols is summarised succinctly by Shannon himself: 

\begin{quote}
    Frequently the messages have meaning; that is they refer to or are correlated according to some system with certain physical or conceptual entities. These semantic aspects of communication are irrelevant to the engineering problem.
\end{quote}

Of course, the benefit of precise definitions of information that are made at the micro-scale is that useful results can be proven, leading to tools for precise quantitative analysis of micro-information. Information theoreticians can talk concretely about units for measuring information (bits), and quantities such as entropy for measuring and comparing sources of information. Common quantities that we will make use of in this chapter include the \emph{joint entropy}: a measure of the uncertainty of a set of variables $\{X_i\}$; and the \emph{entropy rate}: a measure of the time density of average information in a random process, e.g., a stream of text, in bits per word.

However, as Shannon acknowledges, this science is necessarily disconnected from the study of \emph{meaning}. If we wish to talk about phenomena like the spread of mis/disinformation, and the important studies of true and false news described above, we need something more than the “engineering problem” of analysing the underlying sequences of 1’s and 0’s. Ideally, we would like to borrow some of the precision of tools and theorems derived for micro-information, but apply them to data at a ‘higher’ level than the micro-level they were derived for. This motivates the middle layer of information between macro- and micro-, the ‘meso-information’ which carries some amount of meaning, but still amenable to scalable quantitative approaches.

\subsection{Meso-information}

In the modern public information environment, it does not necessarily make sense to think of the fundamental unit of information as being a bit. This is similar to our everyday experience, where we do not measure time and space with SI units (seconds and metres), preferring larger, human-scale quantities (minutes, hours, years, kilometres, miles) that are more intuitive. The same goes for information. Talking about information in terms of binary 0’s and 1’s is similarly unintuitive, and it makes sense to deal with a scale of information that accords better with our experience of information generation and consumption. 

We therefore define a ‘unit’ of information in the modern public information environment as a single word, drawn from some vocabulary. This scale of information is interesting, because it allows us to reason about datasets that we have some familiarity with and are tangible – words, sentences, tweets, posts – but that we can nonetheless perform quantitative data analysis on and model mathematically. Particularly when dealing with text data, it is arguable that a more appropriate packet of information might be a short block of text – a sentence, paragraph, or in terms of social media data, a single post by a user. Such groupings of words are the typical blocks in which text-based data are organised for researchers, and might reasonably be said to communicate a single idea or piece of \emph{meaning}. However, practical mathematical aspects become important here. Whereas typical estimates of vocabulary size (for college-educated English-speakers) tend to be in the range of 10,000-20,000 words \cite{d1991toward}, the underlying distribution of sentences is orders of magnitudes higher – the distribution of 3-word sentences is already over 1 trillion sentences. This means the probability of any particular sentence quickly becomes vanishingly low, making quantitative analysis impractical.

For the reader (or author) who is mathematically- or data scientifically-inclined, the meso-scale for information is sufficiently interesting, yet allows us to make some progress. In the remainder of this chapter we will therefore largely focus on information at the meso-scale, understanding that this is fundamental for analysing macro-scale information as well. The mathematical modelling literature largely treats information as a 0/1 binary variable, however we will review some more recent works which attempt to model and analyse the generation and propagation of words over social networks as well. In contrast, the opinion modelling literature (see Chapter 6) treats opinions as a real-valued number rather than a binary variable. 

Our aim for the remainder of this chapter is to discuss quantitative methods for understanding the \emph{generation} and \emph{propagation} of information through the public information environment, at the level of words.  The remainder of the chapter therefore has two main sections: firstly, we discuss methods for measuring meso-information propagation through text, and then we discuss some mathematical modelling approaches to simulate and hopefully better understand the process of information generation. In both cases we focus largely on social networks and online social media, however the quantitative approaches described are largely platform-agnostic, relying only on the availability of text-based data, and possibly with accompanying timestamps for when each piece of text was produced. Platforms with vastly different affordances, especially audiovisual-centric ones (e.g., TikTok) may require some level of preprocessing to directly apply the methods we discuss below, however in principle can be treated similarly.

\section{Measuring information propagation}

As described above, a rich theoretical basis for monitoring and measuring information propagation or information flow exists, via information theory. While information theory was originally developed in the context of early telecommunications in the 1940s, particularly around binary sequences, many of the ideas are still relevant at the scales we are discussing here. It is certainly mathematically possible to apply the definitions of entropy and derived quantities to words from large vocabulary rather than 1’s and 0’s (from a vocabulary of size 2), and we will make use of this generalisation below. However, there has been a significant literature applying information-theoretic techniques directly to some proxies for information flow, which are themselves well worth discussing.

An obvious challenge with measuring information flow is the complexity of natural language. Therefore, many researchers and practitioners have opted to use various different proxies for information, particularly quantities that are straightforward to count and quantify, and analyse the propagation of those from data. In the online information environment, keywords are a very common quantity to use, being easy to count through a simple string-matching algorithm. Time series analyses can then be applied, including modern tools like Granger causality or CCM to do data analysis and derive results empirically. These methods are discussed in more detail in Chapter 8. Such methods have been used to measure the diffusion of keywords through blogs \cite{gruhl2004information} as well as on social media platforms like Twitter \cite{lotan2011arab} and Facebook \cite{bakshy2015exposure}. Behaviours, such as joining forums, taking some action on a post (commenting or liking), or some real-world action like downloading a file, can be used as proxies for underlying information flow – indeed, many authors are primarily aiming to study behaviour patterns (e.g., coordinated behaviour) rather than focussing on information flows. Large-scale studies have used proxies for information flow such as registration for a particular health-related forum \cite{centola2010spread}, downloads of applications \cite{aral2009distinguishing}, and sharing of information on social media platforms \cite{aral2012identifying}, as ways to infer information flow between individuals. On Twitter specifically, the spread of hashtags is a very common proxy for information flow between individuals \cite{romero2011differences}. A major contributing factor to this avenue of research is the affordances of Twitter’s research application programming interface (API) itself, which makes it easy to collect large datasets based on keywords and hashtags. While all of these studies make valuable contributions, and certainly show meaningful signals of underlying information flows, we note that each use proxies for those flows, and are in fact measuring the diffusions of some keywords or other derived quantities. 

Of particular relevance for the application of information-theoretic tools are temporally-based approaches, which analyse the timings of postings made to social media as the proxy for information flow \cite{ver2012information,borge2016dynamics}. These works tend to bin time into discrete units, and then record whether or not a posting was made by a user within each bin. This has the effect of encoding a user’s activity on the platform as a sequence of 1’s and 0’s, indicating whether or not they have posted. Information-theoretic tools can then be applied directly to these sequences of data, and quantities like entropy and cross entropy can then be used to measure coordination between users, which can be suggestive of information flows. While also using proxies for information, these approaches have much in common with the information-theoretic approaches we will discuss below.

The limitation of both of the above approaches is that they do not use the full extent of information that is available. By focussing on post timings only, temporally-based approaches do not utilise any of the content of the postings themselves. Conversely, keyword-based approaches only use a fraction of the words that are available in a given post. While these keywords may be highly informative depending on the research problem under consideration, there is certainly more useful data that gets stripped out from analysis in these approaches. We note that there are many contexts where the stripping-out of content is necessary, particularly to preserve privacy. Indeed, when studying mobile phone data, analysing the content of messages is prohibited by law and not available, so timing-based techniques remain absolutely necessary in these contexts. However, public social media data presents the unique opportunity to analyse both the timings and full content of messages, and obtain a deeper understanding of information flows at the meso-scale than is typically availed by proxy-based approaches, which essentially reduce meso-scale data to a micro-scale of 1’s and 0’s.

Information theory remains well-suited to analysing modern text-based information flows. Indeed, it is fundamental for learning how algorithms interact with data and use it to make inferences about individuals and groups. With generalisability in modern machine learning algorithms depending critically on the ability to encode high-dimensional data in low-dimensional subspaces, information theory and machine learning are essentially ``two sides of the same coin" \cite{mackay2003information}. Furthermore, with the large volumes of text- and timing-based data available from modern online sources, algorithmic methods are the only scalable approach to understanding large-scale information flows.

\subsection{Shannon entropy}

The most basic measure of information flow that might be used for text is \emph{entropy}, a quantitative measure of the level of uncertainty in a sequence of symbols (here, we will focus on text, with individual symbols being words drawn from a vocabulary). As examples, the archetypal monkeys banging randomly on typewriters would produce high-entropy, unpredictable random text. At the other end of the spectrum, Jack Torrance typing “all work and no play makes Jack a dull boy” on his typewriter \cite{king2007shining} is very low-entropy, highly-predicable text. The original mathematical way to measure this is through the Shannon entropy $H$, defined as 

\[
H = -\sum_{i}p_i\log_2(p_i)
\]
where $p_i$ is the probability of symbol $i$ occurring. This can apply directly to an observed text, by simply counting the number of occurrences of each word (or symbol of choice) to estimate probabilities, and then summing over the observed vocabulary. Moreover, given an estimated entropy $H$ and vocabulary size $N$, a measure of \emph{predictability} $\Pi$ \cite{cover1999elements} can be estimated (or at least a reasonable upper bound), which is the probability of an ideal algorithm predicting the next word correctly given the history:

\[
H = (1 - \Pi)\log_2 \left( \frac{N-1}{1 - \Pi}\right) - \Pi \log_2(\Pi).
\]

This gives an intuitive measure between $[0,1]$ that is inversely related to entropy: low-entropy text has high predictability, and vice versa. Note that a transcendental equation is required to be solved numerically to estimate $\Pi$ from an observed $H$ and $N$.

These definitions extend to pairwise information measures as well: the cross entropy $H_\times$ measures how well text generated by a probability distribution $p$ can be predicted from another probability distribution $q$:

\[
H_\times(p,q) = - \sum_i p_i \log_2(q_i).
\]

Here the sum is taken over the combined vocabulary defining $p$ and $q$. The cross-predictability can be calculated as above, where $N$ becomes the size of the combined vocabulary.

The Shannon entropy and cross entropy are extremely useful tools for measuring information flows in the modern public information environment. However, there are some subtleties which necessitate the use of slightly more sophisticated tools. The most important of these is one of the underlying assumptions of Shannon entropy when applied to an information-generating process: Shannon entropy effectively assumes that the underlying process that generates the probability distributions $p$ and $q$ above is \emph{independent and identically distributed} (iid). A realisation of an iid process is generated by repeatedly sampling from a given distribution, with no memory. In this context, that means that text is generated by randomly drawing words from the vocabulary, with no notion of phrasing or common patterns. In effect, this removes time from the definition of entropy, because a sequence of iid text starting from one time is in principle no different from a sequence starting from any other time. If we wish to measure information flows between individuals who are generating text data, this time-dependency is absolutely essential. It is therefore necessary to introduce more sophisticated entropy estimators that do not rely on the iid assumption.

\subsection{Non-parametric temporal entropy estimators}

There are a number of approaches to estimating entropy for sequences that may have some time-correlations in them. In particular, we are interested in \emph{non-parametric} entropy estimators, because an underlying model for natural language is unobtainable – or if a machine learning-based model could be found for a given piece of text, it would necessarily have a large number of parameters, and/or not generalise well \cite{mackay2003information}. In either case, a parametric estimator would be impractical.

Kontoyiannis \cite{kontoyiannis1998nonparametric} proposes a reasonably efficient estimator for the entropy rate $h$, given a sequence of words $P$:

\[
h(P) = \frac{N_P \log_2(N_P)}{\sum_i \Lambda_i(P|P)}.
\]

Here $N_P$ is the length of $P$, and $\Lambda_i(P|P)$ is the length of the shortest subsequence of words in $P$, beginning at position $i$, that has not previously been seen in $P$. This quantity requires a string-matching to be done at every position in the sequence $P$, however this can be done efficiently, making the entire calculation no worse than $N\log^2(N)$ \cite{smart2025faster}. With this estimator, predictability can be defined as above.

A useful expression that approximates the cross entropy between texts $P$ and $Q$ can also be defined:

\[
h(P|Q) = \frac{N_P \log_2(N_Q)}{\sum_i \Lambda_i(P|Q)},
\]

where now $\Lambda_i (P|Q)$ is the shortest substring in $P$ not seen previously in $Q$. An estimator of the relative entropy (or Kullback-Leibler divergence), similar to this expression, was introduced by Ziv and Merhav \cite{ziv1993measure}. 

\begin{figure}
    \centering
    \includegraphics[width=\linewidth]{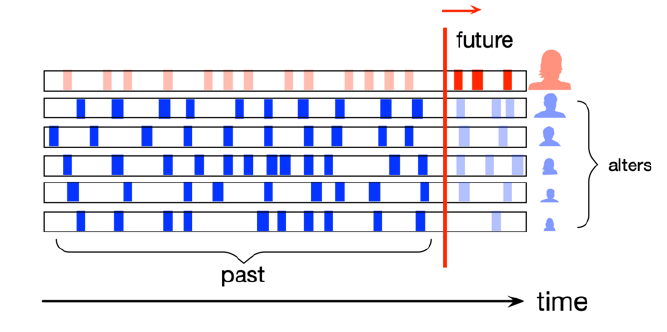}
    \caption{Cumulative cross entropy. The estimator looks for information in the red ego's texts that is found in the past of the blue alters.}
    \label{fig:CCEfig}
\end{figure}

Furthermore, this cross entropy estimator can be extended from a pairwise definition to a definition of \emph{cumulative cross entropy} \cite{bagrow2019information} for the information flow to $P$ from a set of other texts $Q$, as follows:
\[
h(P|\mathcal{Q}) = \frac{N_P \log_2(N_{P\mathcal{Q}})}{\sum_{i=1}^{N_P} \Lambda_i(P|\mathcal{Q})}
\]
where $N_{P\mathcal{Q}} = \sum_\mathcal{Q} w_\mathcal{Q} N_\mathcal{Q} / \sum_\mathcal{Q} w_\mathcal{Q}$ and $w_\mathcal{Q}$ is the number of times that matches from $P$ are found in $\mathcal{Q}$. Note that $\sum_\mathcal{Q} w_\mathcal{Q}\geq N_P$ due to possible ties, with equality holding if no ties occur. Figure \ref{fig:CCEfig} shows how cumulative cross entropy is calculated in practice. We aim to estimate the flow of information from the blue ‘alters’ towards the red ‘ego’. The blue and red boxes represent texts authored by each individual at different times. First, sequences of timestamped texts are arranged in time, with the alters’ texts interleaved. Cross-matches $\Lambda_i$ are then calculated at each position in time, sweeping forward from the earliest time, and always looking for shortest substrings written by the red ego that have not been seen in any of the alters’ past text histories (the dark-coloured boxes). These $\Lambda_i$’s are summed, and used to calculate the cumulative cross entropy $h(P|\mathcal{Q})$.

These non-parametric entropy estimators have been used to estimate information flows in both real and simulated social media contexts. In particular, cumulative cross entropy applied to Twitter data showed that 95\% of the potential predictive accuracy for an individual is achievable using their social ties only, without requiring that individual’s data, and that as few as 8–9 of an individual’s contacts are sufficient to obtain predictability compared with that of the individual alone \cite{bagrow2019information}. The non-parametric cross entropy estimator was used to reveal dependencies between online news media outlets, with large media organisations tending to lead smaller ones in terms of content and breaking news \cite{south2022information}. In other contexts, the Kontoyiannis non-parametric entropy estimator has been applied to mobility data to estimate bounds on individuals’ predictability of movement \cite{song2010limits,chen2022contrasting}. Importantly, these information-theoretic bounds on predictability are \emph{independent} of a particular machine learning algorithm or architecture used, and represent an upper limit of predictability that a given machine learning algorithm might achieve on a particular prediction task.

Both proxies and entropy estimators – both parametric and non-parametric – are useful measures of information flow from text. Careful choice of proxies for information can reveal illuminating insights about information flows in specific contexts. Even timing-based proxies, which remove text content entirely, can be revealing when combined with information-theoretic or network approaches, and can be essential when content cannot be studied for legal or ethical reasons. Non-parametric estimators, while more computationally-expensive, utilise the full extent of information available, and provide results about information flows at the meso-scale of words that are algorithm-independent. This makes them an attractive tool for studying information flows at the meso-scale. However, these tools are all empirical, and only purport to measure the \emph{propagation} of information between individuals, not model the \emph{production} of information. Such tools allow us to understand \emph{how} information spreads, but not necessarily understand the underlying mechanisms for why information spreads. To do this we need to make some assumptions and attempt to create mathematical models of information generation, which we turn to next.

\section{Modelling information production}

Modelling the production of new information in the public information environment is a highly challenging task. As well as the considerations described above in terms of macro-information versus meso- and micro-information, it is clear that the creation of new information is a complex interaction between individual-level cognitive processes, platform affordances \cite{graham2019affording}, and external, exogenous events \cite{sornette2003endogenous}. This presents a challenge for any modeller wanting to create parsimonious models, and we cannot attempt to model all factors at once. Indeed, the other chapters of this book discuss various aspects of this problem, from a variety of disciplinary perspectives, highlighting the deeply transdisciplinary nature of this challenge. 

Furthermore, it is important to distinguish between models of the \emph{generation} of information and the \emph{transmission} or \emph{diffusion} of information. Information transmission, particularly when considering information proxies like behaviour adoptions or the sharing of some chosen keyword or hashtag, is typically modelled by some form of diffusion, either stochastic or deterministic. The field of \emph{complex contagion} (as opposed to the \emph{simple contagion} that governs phenomena like epidemics) has arisen for modelling information-like processes \cite{guilbeault2018complex}, and is a rich field of its own. In complex contagion, transmission typically occurs via some form of social reinforcement mechanism, which specifies the propensity of one individual to become ‘activated’ by a piece of information, based on the activation status of their neighbours. These social reinforcement functions are a critical piece of complex contagion models, and how to choose them appropriately is a significant question in that field. Furthermore, we remark that complex contagion models typically assume discrete 0/1 state variables (partly due to their connection to epidemiological models), which aligns them more closely with the micro-information concept described above. We therefore mention complex contagion models only briefly here, particularly in connection with the `meso-level' quoter model we introduce below.

It is important to note however, in all of the above discussion, that the underlying \emph{network} plays a fundamental role. New information does not get generated in a vacuum, particularly online, but rather through a synthesis of a number of inputs, including from ones’ peers. Furthermore, if we assume that the online social world plays an important part in the modern public information environment, it is clear that to model the generation of new information that social networks must be a part of both the production and propagation of new information.

For this reason, when attempting to model the production and propagation of information in the public information environment, we make the following stipulations: (i) we will focus on the production and propagation of words, as befitting the meso-scale at which we measure information, and; (ii) networks of interacting entities (individuals, organisations, users) must play an important role. We will not attempt to incorporate cognitive processes or exogenous events into these mathematical models (at least, not in this chapter), but rather to write down a ‘generative model’ for text, similar to those derived in natural language processing applications like topic modelling \cite{blei2012probabilistic}, which nonetheless incorporates networked aspects between individuals.

\subsection{A quoter model for information production}

Bagrow \& Mitchell introduced a conceptual mathematical model for information production and propagation in an online social environment, called the ‘quoter model’ \cite{bagrow2018quoter}. This model captures the desired features above, and also is amenable to the temporal cross entropy approaches described earlier in this chapter. It serves as a useful testbed (similar to an agent-based model) for exploring the effects of different social network structures (particularly motifs such as those used in ERGMs, see Chapter 7), and different information-generation processes.

The model assumes that a set of individuals (or text-producing entities) $V$ are embedded in some weighted directed social network $G = (V,E)$, where a set $E$ of edges connects the individuals together. An edge $(i,j)$ represents communication from node $i$ to node $j$, and weights $p_{ij}$ on these edges represent some strength of connection -- the strength of a social tie, in the case of traditional social networks. There are no constraints on the type of network that $G$ can be – experiments have explored Erdos-Renyi and Barabasi-Albert networks \cite{newman2018networks}, as well as real social networks derived from data.

Each individual $i$ generates a stream of words through a process of either writing new text from some underlying vocabulary distribution $W(w)$, or ‘quoting’ from their network neighbours. For mathematical simplicity here we will take this text-production process to be a simple iid process, however the simulation model is independent of this process. Simple iid processes allow some theoretical results to be proven (as information-theoretic results can be proven for micro-information under similar assumptions), but the modelling and simulation framework is extensible to a wide class of processes. 

At each timestep, an individual $i$ generates a number of new words $\lambda_i$, drawn from an integer-valued length distribution $L(t)$. For example, choosing $L(t)$ to be a Poisson distribution with a parameter of 3 gives results that are comparable to Twitter data. From here, the text generation process proceeds as follows. At each timestep:
\begin{enumerate}
\item 
    Choose pair of nodes $(i,j)$ at random (weighted by $p_{ij}$)
\item 
	Node $i$ writes $n \sim L(t)$ words:
    \begin{itemize}    
        \item 	if $i = j$, $i$ draws from $W(w)$ to generate new text;
        \item if $i \ne j$, select $n$ words from somewhere in $j$’s past to ‘quote’
    \end{itemize}
	\item Append the new message to $i$’s word stream, choose another node $i$ and return to Step 1. 
\end{enumerate}

The second part of Step 2 therefore simulates the ‘quoting’ behaviour that takes place in the public information environment, where individuals share or retweet each other’s content on social media, or news organisations quote each other or individuals. The first part of Step 2 simulates the generation of new content. In numerical experiments this has been done by drawing iid from a Zipf distribution (a common language-like distribution), however this has been for computational simplicity and the ability to prove theoretical results -- more realistic-looking text could easily be simulated here. Similarly, for simplicity we only consider uniformly randomly quoting text over $j$’s entire text history. Extensions to this model could consider more realistic, time-dependent quoting mechanisms; for example, retweeting behaviour is known to be heavy-tailed in time \cite{mathews2017nature}, which would be interesting to incorporate.

The quoter model has been used to explore a number of phenomena. In \cite{bagrow2018quoter} parameters in the model were related to quantities (such as $\Lambda_i (P|Q)$ ) underlying the non-parameteric cross entropy estimators described above for quantifying information flow. A variety of network structures were also explored, with the more realistic Barabasi-Albert networks being found to be slightly better than Erdos-Renyi random networks at promoting information flow. At a more granular level with regards to network structures, ‘fork’ structures were found to be more effective than ‘collider’ ones at promoting information flows, in accordance with social network theory more broadly. The rate of attenuation of information along a chain of quoting users could also be effectively characterised.

By way of comparison to the traditional diffusion-based models mentioned above, Pond \emph{et al.} examined density-dependent information flows using the quoter model \cite{pond2020complex}. Interestingly, they found that the quoter model reproduces one of the characteristic aspects of complex contagion models -- decreasing information flows for higher-density networks -- without the need for the social reinforcement function characteristic of complex contagion models. This was seen in both simulated and real networks. Evidence of the so-called ‘weakness of long ties’ phenomenon characteristic of complex contagion processes \cite{centola2007complex} was also observed in simulations of the quoter model. This suggests a line of enquiry around the types of factors that might be required to adequately define a social reinforcement function, with information flows playing a critical role. It also suggests that the density-inhibited information flows observed in complex contagion might be a result of information being ‘drowned out’ by too much ‘crosstalk’ in online social communication. This begins to suggest a role for cognitive processes and cognitive capacity in mathematical models of information flows, meaning a possible avenue towards a model combining cognitive science, information theory, and observed online behaviours.

\section{Discussion}

In this chapter we have presented a conceptual framework for thinking about the production and propagation of information within the public information environment. We argue that there is necessarily a trade-off between the commonly-held (macro) notion of ‘information’ in the sense of \emph{meaning} and the (micro) information-theoretic sense, with the micro-scale providing useful tools, but not being easily applicable to macro-scale. The meso-scale of information-theoretic tools applied to words and small chunks of text presents a possible ‘Goldilocks zone’ between the two, but with care still needing to be applied.

We reviewed a number of approaches for measuring information propagation at the meso-scale, including highly-scalable but simplistic proxies such as keywords, hashtags, and timing-based approaches. These approaches are attractive due to their simplicity and ability to use a wide range of quantitative approaches (time series methods, machine learning, network, and time-independent information-theoretic approaches), however suffer from not using the full extent of information available. By comparison, methods derived from non-parametric temporal entropy estimation provide a way to use all of the data available in text-based sources (both timings and text content), and have been applied to a number of data sources to reveal useful insights about information flow.

There exist a number of technical challenges with non-parametric entropy estimation, and a number of variations on the algorithm. Firstly, variants on the estimator described in this chapter exist \cite{wyner1989some,ornstein1993entropy}, and implementations of these show potential for leading to more efficient algorithms. Indeed, recently large langauge models have been used for Lempel-Ziv-like compression \cite{valmeekam2023llmzip}, and similarly show great potential for entropy estimation. The Kontoyiannis estimator can exhibit slow convergence \cite{bagrow2019information}; finite-size bias corrections may be possible under some reasonable assumptions on the type of process responsible for text generation. In terms of empirical research, there is great potential to map large-scale information flows in e.g., online social media platforms; this presents a technical challenge, hopefully ameliorated somewhat by efficiency gains in the estimation algorithm itself. Finally, predicting information flows in networks from observed data is non-trivial (e.g., there are a number of possible ways to combine cross entropy and predictability information to make a prediction on the direction and strength of influence); some preliminary approaches have been explored \cite{south2022information}, however these are yet to be tested in large-scale real datasets.

A number of issues around modelling the production and propagation of information are highlighted. We presented a conceptual mathematical model, the quoter model, as a useful simulation model with which to explore the relationships between ‘medium’ (the underlying social network structure) and ‘message’ (text generation processes). Similarly to an agent-based model, the quoter model can be used as a sandbox for exploring different parameter regimes and simulating how a complex networked public information environment responds to changes in structure or behaviour of individual actors. Furthermore, the quoter model presents possible avenues towards understanding complex contagion phenomena, as well as connecting cognitive processes with observed online behaviour through mathematical models. A gap exists between measuring information propagation phenomenologically via data science techniques, and modelling approaches to understand the combined information generation-propagation process. One hope for models such as the quoter model described here are to bridge this gap between theory and observation.

There are a number of future research directions for models such as the quoter model. How to tailor these models to real social networks, and methods for parameter estimation from real data, remain open problems. Also, if these models are truly to bridge the gap between meso- and macro-information, that is, to model the generation of propagation and meaningful information, a necessary condition is the inclusion of some notion of topics, or varying degrees of truth/falsehood such as is modelled in the opinion dynamics literature (Chapter 6). Combining quoter models with topic modelling approaches such as latent Dirichlet allocation \cite{blei2003latent} or network topic models \cite{gerlach2018network} could be a first step towards this goal.

\begin{acknowledgement}
Many thanks to James P.~Bagrow for the figure. I wish to acknowledge support from the Australian Government through the Australian Research Council’s Discovery Projects funding scheme (project DP210103700).
\end{acknowledgement}

\bibliographystyle{unsrt}
\bibliography{LMbib}

%



\end{document}